\documentclass[twocolumn,superscriptaddress,showkeys,nofootinbib]{revtex4-2}
\usepackage{graphicx}

\RequirePackage{lineno}
\usepackage[hidelinks]{hyperref}
\usepackage{textgreek}
\usepackage{booktabs}
\usepackage{amsmath}
\usepackage{xcolor,soul}

\usepackage{xspace}
\newcommand{\nuGeN} {{{$\mathrm{\nu}$GeN }}}
\newcommand{\GeN} {{{$\mathrm{\nu}$GeN}}}

\begin{document}

\title{Search for antineutrino capture on $^{72}Ge$ nucleus with $^{72m}Ga$ in the final state}

\author{ V.~Belov}
\affiliation{Dzhelepov Laboratory of Nuclear Problems, Joint Institute for Nuclear Research, 6 Joliot-Curie, 141980, Dubna, Russia}

\author{A.~Bystryakov}
\affiliation{Dzhelepov Laboratory of Nuclear Problems, Joint Institute for Nuclear Research, 6 Joliot-Curie, 141980, Dubna, Russia}
\affiliation{Lebedev Physical Institute of the Russian Academy of Sciences, 53 Leninskiy Prospect, 119991, Moscow, Russia}
\affiliation{Dubna State University, 19 Universitetskaya St., 141980, Dubna, Russia}

\author{ M.~Danilov}
\affiliation{Lebedev Physical Institute of the Russian Academy of Sciences, 53 Leninskiy Prospect, 119991, Moscow, Russia}

\author{ B.~Degtyarev}
\affiliation{National Research Nuclear University MEPhI (Moscow Engineering Physics Institute), 115409, Moscow, Russia}

\author{ M.~Dovbnenko}
\affiliation{Dzhelepov Laboratory of Nuclear Problems, Joint Institute for Nuclear Research, 6 Joliot-Curie, 141980, Dubna, Russia}
\affiliation{Lebedev Physical Institute of the Russian Academy of Sciences, 53 Leninskiy Prospect, 119991, Moscow, Russia}

\author{S.~Evseev}
\affiliation{Dzhelepov Laboratory of Nuclear Problems, Joint Institute for Nuclear Research, 6 Joliot-Curie, 141980, Dubna, Russia}

\author{N. Gorshkov}
\affiliation{Dzhelepov Laboratory of Nuclear Problems, Joint Institute for Nuclear Research, 6 Joliot-Curie, 141980, Dubna, Russia}

\author{G.~Ignatov}
\affiliation{Lebedev Physical Institute of the Russian Academy of Sciences, 53 Leninskiy Prospect, 119991, Moscow, Russia}

\author{S.~Kazartsev}
\affiliation{Dzhelepov Laboratory of Nuclear Problems, Joint Institute for Nuclear Research, 6 Joliot-Curie, 141980, Dubna, Russia}

\author{ J.~Khushvaktov}
\affiliation{Dzhelepov Laboratory of Nuclear Problems, Joint Institute for Nuclear Research, 6 Joliot-Curie, 141980, Dubna, Russia}

\author{ T.~Khussainov}
\affiliation{Dzhelepov Laboratory of Nuclear Problems, Joint Institute for Nuclear Research, 6 Joliot-Curie, 141980, Dubna, Russia}
\affiliation{Institute of Nuclear Physics of the Ministry of Energy of the Republic of Kazakhstan, 1 Ibragimov Street, 050032, Almaty, Kazakhstan}

\author{ A.~Konovalov}
\email[]{a.konovalov@lebedev.ru}
\affiliation{Lebedev Physical Institute of the Russian Academy of Sciences, 53 Leninskiy Prospect, 119991, Moscow, Russia}

\author{A.~Kuznetsov}
\affiliation{Dzhelepov Laboratory of Nuclear Problems, Joint Institute for Nuclear Research, 6 Joliot-Curie, 141980, Dubna, Russia}

\author{V.H.~Le}
\affiliation{Dzhelepov Laboratory of Nuclear Problems, Joint Institute for Nuclear Research, 6 Joliot-Curie, 141980, Dubna, Russia}
\affiliation{Institute of Fundamental and Applied Sciences, Duy Tan University, Ho Chi Minh City, 70000, Viet Nam}

\author{A.~Lubashevskiy}
\email[]{lubashev@jinr.ru}
\affiliation{Dzhelepov Laboratory of Nuclear Problems, Joint Institute for Nuclear Research, 6 Joliot-Curie, 141980, Dubna, Russia}
\affiliation{Lebedev Physical Institute of the Russian Academy of Sciences, 53 Leninskiy Prospect, 119991, Moscow, Russia}
\affiliation{Dubna State University, 19 Universitetskaya St., 141980, Dubna, Russia}

\author{D.~Medvedev}
\affiliation{Dzhelepov Laboratory of Nuclear Problems, Joint Institute for Nuclear Research, 6 Joliot-Curie, 141980, Dubna, Russia}

\author{D.~Ponomarev}
\affiliation{Dzhelepov Laboratory of Nuclear Problems, Joint Institute for Nuclear Research, 6 Joliot-Curie, 141980, Dubna, Russia}
\affiliation{Lebedev Physical Institute of the Russian Academy of Sciences, 53 Leninskiy Prospect, 119991, Moscow, Russia}

\author{D.~Sautner}
\email[]{sautner.do@phystech.edu}
\affiliation{Lebedev Physical Institute of the Russian Academy of Sciences, 53 Leninskiy Prospect, 119991, Moscow, Russia}
\affiliation{Moscow Institute of Physics and Technology, 9 Institutskiy per., 141700, Dolgoprudny, Russia}

\author{K.~Shakhov}
\affiliation{Dzhelepov Laboratory of Nuclear Problems, Joint Institute for Nuclear Research, 6 Joliot-Curie, 141980, Dubna, Russia}

\author{ E.~Shevchik}
\affiliation{Dzhelepov Laboratory of Nuclear Problems, Joint Institute for Nuclear Research, 6 Joliot-Curie, 141980, Dubna, Russia}

\author{M.~Shirchenko}
\affiliation{Dzhelepov Laboratory of Nuclear Problems, Joint Institute for Nuclear Research, 6 Joliot-Curie, 141980, Dubna, Russia}

\author{R.F.~Siro}
\affiliation{Moscow Institute of Physics and Technology, 9 Institutskiy per., 141700, Dolgoprudny, Russia}

\author{P.~Thanh}
\affiliation{Dzhelepov Laboratory of Nuclear Problems, Joint Institute for Nuclear Research, 6 Joliot-Curie, 141980, Dubna, Russia}

\author{S.~Rozov}
\affiliation{Dzhelepov Laboratory of Nuclear Problems, Joint Institute for Nuclear Research, 6 Joliot-Curie, 141980, Dubna, Russia}

\author{I.~Rozova}
\affiliation{Dzhelepov Laboratory of Nuclear Problems, Joint Institute for Nuclear Research, 6 Joliot-Curie, 141980, Dubna, Russia}

\author{S.~Vasilyev}
\affiliation{Dzhelepov Laboratory of Nuclear Problems, Joint Institute for Nuclear Research, 6 Joliot-Curie, 141980, Dubna, Russia}

\author{E.~Yakushev}
\email[]{yakushev@jinr.ru}
\affiliation{Dzhelepov Laboratory of Nuclear Problems, Joint Institute for Nuclear Research, 6 Joliot-Curie, 141980, Dubna, Russia}

\author{I.~Zhitnikov}
\affiliation{Dzhelepov Laboratory of Nuclear Problems, Joint Institute for Nuclear Research, 6 Joliot-Curie, 141980, Dubna, Russia}
\affiliation{Lebedev Physical Institute of the Russian Academy of Sciences, 53 Leninskiy Prospect, 119991, Moscow, Russia}

\collaboration{\nuGeN Collaboration}

\date{\today}

\begin{abstract}

This work presents the first search for the reactor antineutrino capture on $^{72}Ge$ by using a metastable $^{72m}Ga$ ($T_{1/2}$=39.7~ms, $E$=119.7~keV) in the final state. The search is performed based on 844~kg$\cdot$days of data acquired by the \nuGeN 1.41-kg germanium spectrometer at the Kalinin Nuclear Power Plant. A 90\% CL upper limit of $(5.1$--$8.0)\times10^{-43}$~cm$^2$/fission is set on the exclusive $^{72}Ge(\bar{\nu},e^+)^{72m}Ga$ cross-section.

\end{abstract}


\maketitle

\section{Introduction}

The standard technique of reactor antineutrino detection relies on the inverse beta decay reaction (IBD) on free protons~\cite{Cowan:1956rrn,Alekseev:2024fuk}. Such a reaction has a relatively low antineutrino energy threshold of 1.81~MeV and benefits from background suppression facilitated by a delayed signal associated with a neutron capture on $^{155,157}Gd$, $^{119}Cd$, $^8Li$, $H$ or other isotopes. An antineutrino may also interact with nuclei in a fashion similar to IBD:
\begin{equation} \label{eq1}
      \bar\nu + {}_{Z}^AX \rightarrow e^+ + {}_{Z-1}^AX.
\end{equation} 
Peculiarities of such a process are related to complexity of a nucleus as a system. Nucleons occupy discrete energy levels and transitions between these levels are affected by conservation of angular momentum, parity as well as Pauli exclusion principle. Antineutrino energy thresholds for such reactions vary significantly depending on a target nucleus and cross-sections differ by orders of magnitude~\cite{Ando:2019yum,Kasurinen:2025qwk,Kasurinen:2026xei,LiquidOConsortium:2023bqe}. Experimental search for antineutrino capture on nuclei is complicated by absence of a delayed signal. For low-energy antineutrinos, the produced neutron remains bound within the daughter nucleus, which de-excites either too fast to be resolved from the prompt energy deposition or too slow to be disentangled from accidental background. Both cases fail to provide a meaningful coincidence-based background suppression. This complication may be overcome if the daughter nucleus is produced in a metastable state with a half-life larger than the time resolution of the detector, but smaller than the typical time between consequent background events.

In this work we, for the first time, suggest and perform a search for reactor antineutrino capture on $^{72}Ge$ with a metastable $^{72m}Ga$ in the final state. This isomer has a half-life of $T_{1/2}$=39.7~ms and de-excitation energy of 119.7~keV~\cite{NuDat3,Abriola:2010ome}. In such a search a high-purity germanium spectrometer (HPGe) can be a target as well as a detector benefiting from an excellent energy resolution. Given the abundance of past, present and planned HPGe-based setups at reactors~\cite{Beda:2012zz,CONUSCollaboration:2024kvo,CONUS:2024lnu,TEXONO:2024vfk,nGeN:2022uje,Colaresi:2021kus,Ricochet:2025bpk,Yang:2024exl} aimed at detecting of the coherent elastic neutrino-nucleus scattering~\cite{Freedman,Kopeliovich:1974mv,COHERENT:2017ipa} and at searches for neutrino electromagnetic properties~\cite{Giunti:2014ixa,Giunti:2024gec}, $^{72}Ge(\bar{\nu},e^+)^{72m}Ga$ reaction may be within the reach of experiments.

Measurements of charged-current neutrino interactions on medium and heavy nuclei can verify the methods of capture cross-section calculations. These cross-sections are a subject for significant uncertainty, yet important for nucleosynthesis in supernovae~\cite{McLaughlin:1995ig,Frohlich:2005ys}. Experimental data on charged-current neutrino interactions may provide information about hypothetical weak axial constant quenching~\cite{Hellgren:2025rap} relevant for $0\nu\beta\beta$ experiments~\cite{Miramonti:2025ges}. The capture of neutrinos from terrestrial sources in the MeV to tens of MeV energy range was measured only for a few medium and heavy nuclei~\cite{Formaggio:2012cpf} including $^{56}Fe$~\cite{Maschuw:1998qh}, $^{71}Ga$~\cite{SAGE:1998fvr,Abdurashitov:2005tb,Kaether:2010ag,Barinov:2021asz} and $^{127}{I}$~\cite{COHERENT:2023ffx}. To our knowledge, no such measurements for antineutrinos, including those from a reactor, exist apart from IBD~(see review in ref.~\cite{Giunti:2016elf}) and capture on a deuteron~\cite{Pasierb:1979fb,Vershinsky:1991fv,Riley:1998ca,Kozlov:1999ct}.

This work is organized as follows. In Section~\ref{sec:Setup}, we describe the \nuGeN setup. Section~\ref{sec:Signal} provides a discussion of the expected antineutrino signal. The dataset and analysis approach are described in Section~\ref{sec:Analysis}. Finally, the sensitivity estimates and the result of the search are provided in Section~\ref{sec:Results}, while its discussion can be found in Section~\ref{sec:Discussion}.

\section{\label{sec:Setup} Experimental setup}

The \nuGeN germanium spectrometer with a mass of $m_d=$1.41~kg is deployed at the $P_{th}=$3.1~GW$_{th}$ unit of the Kalinin Nuclear Power Plant~(KNPP). The setup is installed on a lifting mechanism allowing the detector to be as close as 11.1~m to the center of the reactor active zone. The reactor itself and construction materials of the unit provide cosmic rays suppression of about 40--50~m of water equivalent at the exposure site. The HPGe spectrometer is surrounded by a multi-layered passive shielding and a muon veto system. A detailed description of the setup and its data acquisition system~(DAQ) can be found in ref.~\cite{nGeN:2025hsd}.

The \nuGeN HPGe detector is equipped with a charge-sensitive preamplifier with a pulsed-reset feedback. Such a preamplifier resets whenever a certain charge is accumulated either due to the leakage current or energy depositions from ionizing radiation. A reset generates an ``Inhibit'' signal, the timestamp of which is recorded by DAQ. A sufficiently large energy deposition, such as that induced by a positron from an antineutrino capture, has a high probability of triggering an Inhibit signal. If Inhibit is triggered, information about the energy deposition size is lost and only its timestamp can be used.

\section{\label{sec:Signal} Expected signal}

\begin{figure}[hbt]
  \begin{center}
    \includegraphics[width=0.92\linewidth]{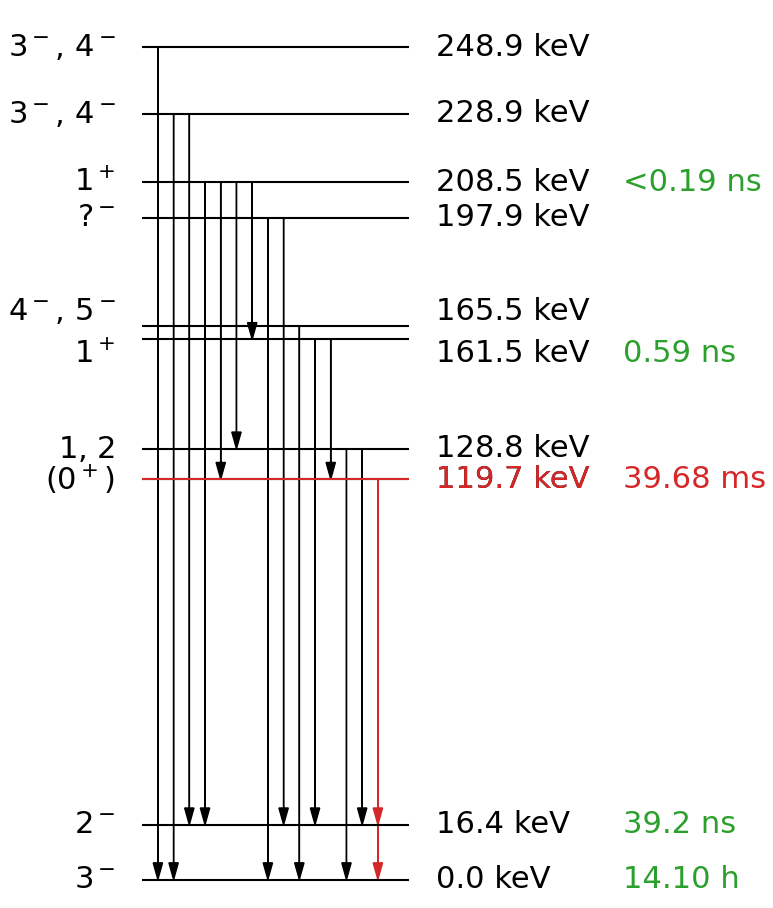}
    \caption{\label{fig:levels} Energy level scheme of $^{72}Ga$ lower excited states, redrawn from ref.~\cite{NuDat3}.}
\end{center}
\end{figure}

The ground state of $^{72}$Ge has $J^P$ of 0$^+$, while the metastable 119.66$\pm$0.05~keV state of $^{72}$Ga is also (0$^+$). It means that direct $^{72}Ge(\bar{\nu},e^+)^{72m}Ga$ reaction meets the definition of an allowed Fermi transition. However, an antineutrino capture with $^{72m}Ga$ in the final state may also go through upper short-lived 1$^+$ levels of $^{72}$Ga mediated by the Gamow-Teller strengths. The scheme of low-energy levels of $^{72}$Ga is available in Fig.~\ref{fig:levels}, while more information can be found in the database~\cite{NuDat3}.

The antineutrino energy threshold for the reaction of interest can be expressed as
\begin{equation} \label{eq1}
      E_{th} = Q_{\beta^-}(^{72}Ga) + 2m_{e}c^2+E_\gamma,
\end{equation} 
where $Q_{\beta^-}(^{72}Ga)\approx3998$~keV~\cite{Abriola:2010ome},  $m_{e}c^2$=511~keV and $E_\gamma$ is energy of a $^{72}$Ga level reaction goes through. For a direct $0^+\rightarrow0^+$ Fermi transition, $E_{th}\approx$5140~keV, allowing a flux about \textcolor{magenta}{$4\cdot10^{11}$}~$\bar\nu/cm^2/s$ above the capture threshold at the \nuGeN location.\footnote{\textcolor{magenta}{For 11.1~m distance,} under assumption of SM2018 antineutrino spectrum model~\cite{SM2018} and the standard fuel fission fractions.}
Given the 1.41~kg mass of a spectrometer and 27.5\% of $^{72}Ge$ in $^{nat}$Ge we conclude that detector contains $n_t=3.22\cdot10^{24}$ target nuclei.

A signature of the antineutrino capture considered in this work is a combination of a prompt and a delayed component. The prompt energy release $E_{prompt}$ from $^{72}Ge(\bar{\nu},e^+)^{72m}Ga$ reaction is associated with a positron and its annihilation, as well as with de-excitation gamma rays in case the reaction goes through the higher-energy levels. The exact distribution of positron kinetic energy $T_e$ depends on the differential cross-section of the reaction of interest which is not available in the literature. However, it is likely that $E_{prompt}$ triggers the preamplifier reset and the corresponding Inhibit signal in \GeN. We evaluate lower and upper limits on such probability by considering two cases.

 Probability of a reset is minimal when the reaction goes through the highest allowed energy level which de-excites with a single gamma ray, while $T_e$ is negligible. This gamma ray is likely to escape the detector minimizing expected $E_{prompt}$. The reactor antineutrino energy ($E_\nu$) spectrum spans up to $\sim10$~MeV, which allows de-excitation gamma-ray energies up to $\sim{4.9}$~MeV given the lowest $E_{th}$ of 5.14~MeV. We perform a Geant4~\cite{GEANT4:2002zbu}~(version 11.4.2) simulation with each toy history including a positron annihilation at rest and a single \textcolor{magenta}{4.9}~MeV gamma ray emission from the same vertex. Such a combination represents an antineutrino capture. The vertices are generated uniformly within the \nuGeN detector and we histogram the resulting values of $E_{prompt}$. This histogram is then convolved with the function representing the average probability of $E_{prompt}$ triggering the reset. The ratio of the histogram integral after the convolution to the total number of toy histories corresponds to the reset probability $\varepsilon_I=35\%$, a representative lower limit for the capture reaction of interest.

 Probability of a reset is maximal when the capture goes directly through the lowest energy level. In this case $E_\gamma=119.7$~keV, $T_e=E_\nu-E_{th}$ and it all is released in the detector. $E_{prompt}$ tends to its maximum for given $E_\nu$, while 511-keV gamma rays still may escape. The simulation of this scenario includes reactor $E_\nu$ spectrum~\cite{SM2018} and takes into account a general parametrization of the capture cross-section dependence on $E_\nu$ and full positron energy $E_e$~\cite{Ejiri:2019ezh}:
\begin{equation} \label{eq2}
      \sigma(E_\nu)\sim p_e E_e F(-Z_f,E_e).
\end{equation} 
Here $p_e$ is the momentum of a positron and $F(-Z_f,E_e)$ is the Fermi function. This function accounts for the distortion of the final-state positron wave function by the Coulomb field of the final nucleus with a charge $Z_f$. The analytical expression for $F(-Z_f,E_e)$ can be found in ref.~\cite{Hill:2023acw}. Each simulation history includes a positron with a uniform distribution of the initial position and an isotropic distribution of the momentum. The corresponding average reset probability is $\varepsilon_I=55\%$.

These two simulation sets result in the 35--55\% estimate for the probability of the reset to be triggered by the prompt energy deposition. The exact value can be evaluated if the final state branching ratios of $^{72}Ge(\bar{\nu},e^+)^{72m}Ga$ in terms of $T_e$ and gamma-ray energies are calculated.

The de-excitation of a metastable ($T_{1/2}$=39.7~ms) $^{72}Ga$ level happens via emission of two gamma rays with the total energy of 119.7~keV. The simulation suggests that in $\varepsilon_\gamma=90.0\%$ cases it results in the full energy photo-absorption peak in the \nuGeN detector.

\section{\label{sec:Analysis} Dataset and analysis}

This study utilizes reactor ON data from two periods of vGeN exposure at KNPP: November~2021--August~2022 {($T_1=223$~days)} and September~2022--January~2024 ($T_2=376$~days). During the former period the distance from the Ge detector to the center of the reactor active zone was $R_1$=12.15~m, while for the latter the detector was moved up to $R_2$=11.1~m. Corresponding antineutrino fluxes are $3.7\times10^{13}$ and $4.4\times10^{13}$ cm$^{-2}$s$^{-1}$.

The fuel fission fractions averaged over the whole dataset are $\alpha_5$=56.8\%~($^{235}$U), $\alpha_9$=30.4\%~($^{239}$Pu), $\alpha_8$=7.2\%~($^{238}$U) and $\alpha_1$=5.6\%~($^{241}$Pu). These fractions are close to those considered ``standard'' ($\alpha_5=58\%$, $\alpha_9=30\%$, $\alpha_8=7\%$, $\alpha_1=5\%$) and result in the average energy of $E_f=205.3$~MeV/fission.

Dynamic range of the DAQ ``high energy'' channel allowed to record energy depositions between 20 and 700~keV throughout the data taking periods under discussion. Unless stated otherwise, all data are considered in anti-coincidence with a signal from the muon veto system: ${\Delta t_\mu\geq110}$~$\mu$s.  This requirement slightly decreases the fraction of livetime to  $\varepsilon_\mu=95.6\%$. Coincidence, when needed, is referred to as ``$\mu$-coincidence'' and assumes $\Delta t_\mu<110$~$\mu$s. All data are acquired with the delay larger than 100~$\mu$s after the Inhibit signal. This latter restriction is related to the characteristic time of the signal baseline restoration after a reset.

\subsection{\label{sec:Calibration} Energy scale and resolution}

For the purpose of this study, the energy calibration of the \nuGeN data above 20~keV is performed based on the in situ gamma-ray lines listed in Table~\ref{tab:ResCalib} in blue. The intensity of these lines is enough to adjust the scale parameters every two weeks and a corresponding energy range includes 119.7~keV, the de-excitation energy of interest.
\begin{table}[hbt]
\caption{\label{tab:ResCalib} In situ gamma-ray and X-ray lines used in analysis.}
\begin{center}
\begin{tabular}{ |p{3.0cm}|p{3.5cm}|} 
 \hline
\centering Source & \centering Nominal energy, keV \tabularnewline
\hline
\centering  $^{70}Ge(n,\gamma)^{71m}Ge$ & \centering 23.43 \tabularnewline
\centering  $^{210}Pb$ & \centering 46.54 \tabularnewline
\centering   \textcolor{blue}{$Pb$ $K_{\alpha2}$} & \centering \textcolor{blue}{72.80} \tabularnewline
\centering   \textcolor{blue}{$Pb$ $K_{\alpha1}$} & \centering  \textcolor{blue}{74.97} \tabularnewline
\centering  $Bi$ $K_{\alpha1}$ & \centering 77.11 \tabularnewline
\centering  $Pb$ $K_{\beta1/\beta3}$ & \centering 84.94/84.45 \tabularnewline
\centering   \textcolor{blue}{$^{74}Ge(n,\gamma)^{75m}Ge$} & \centering  \textcolor{blue}{139.7}\tabularnewline
\centering   \textcolor{blue}{$^{70}Ge(n,\gamma)^{71m}Ge$} & \centering  \textcolor{blue}{198.3}\tabularnewline
\centering  $^{214}Pb$ & \centering 242.0, 295.2, 351.9 \tabularnewline
\centering  $^{214}Bi$ & \centering 609.3 \tabularnewline
\centering  $^{137}Cs$ & \centering 661.7 \tabularnewline
\hline
\end{tabular}
\end{center}
\end{table}

\begin{figure}[hbt]
  \begin{center}
    \includegraphics[width=1\linewidth]{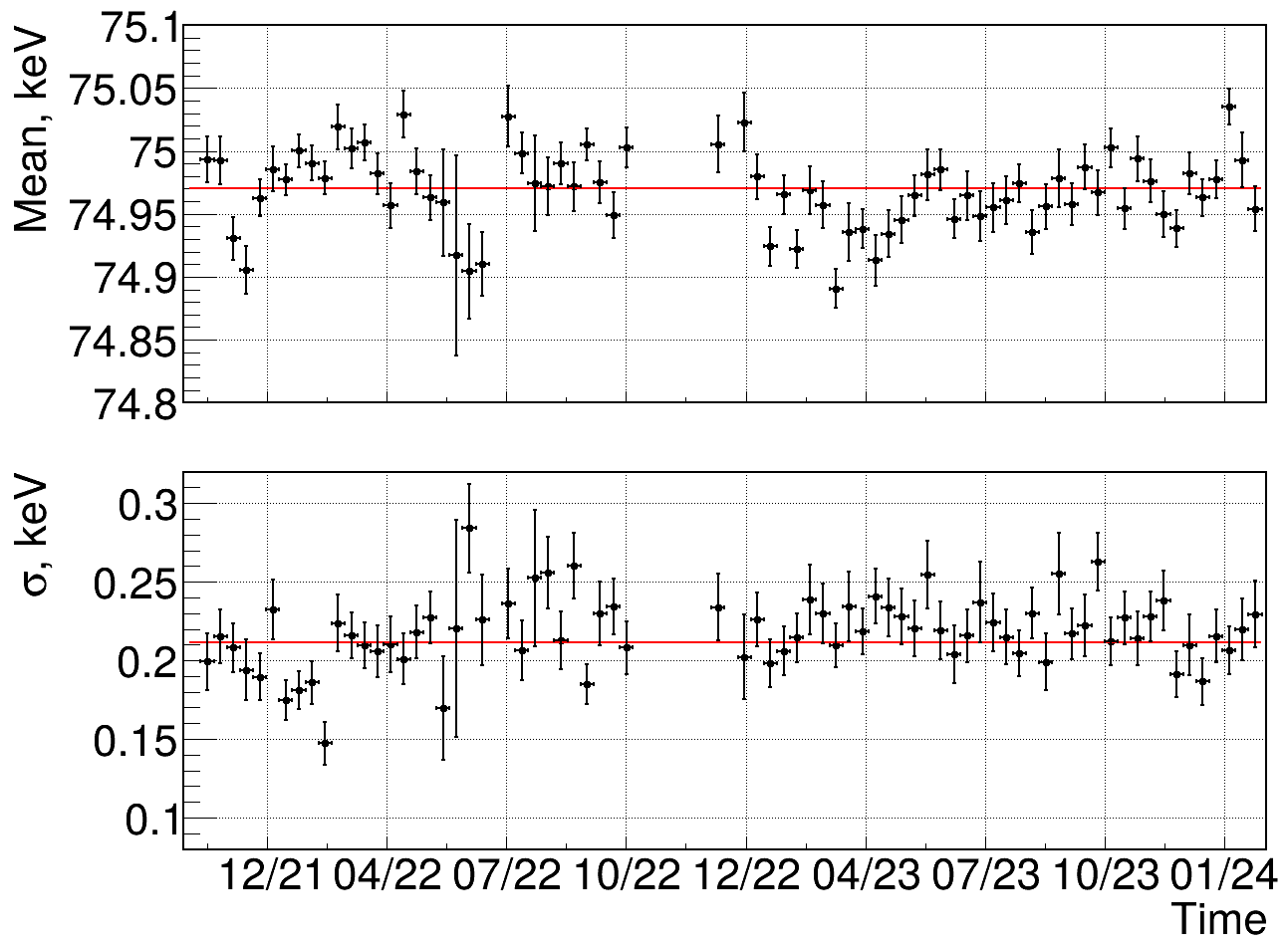} \caption{\label{fig:Xstab} Stability of the Gaussian fit mean $\mu$~(top) and resolution $\sigma$~(bottom) of the $Pb$ $K_{\alpha1}$ line over time. Red lines show the results of the fits with a constant.}
\end{center}
\end{figure}

Stability of the energy scale calibration and energy resolution is verified based on the 74.97~keV $Pb$ $K_{\alpha1}$ line acquired in $\mu$-coincidence. The  number of events in the photo-peak for this subselection is much larger than for anti-coincidence, which makes it statistically independent from the energy calibration and sensitive to variations of the detector parameters. The root mean square (RMS) of values from Fig.~\ref{fig:Xstab}~(top) is 0.03~keV, which is much lower than the characteristic $\sigma\approx0.21$~keV from Fig.~\ref{fig:Xstab}~(bottom). Thus, fluctuations of the energy scale, if present, contribute negligibly to observable width of the corresponding photo-peak. The same is expected for 119.7~keV.

\begin{figure}[hbt]
  \begin{center}
    \includegraphics[width=1\linewidth]{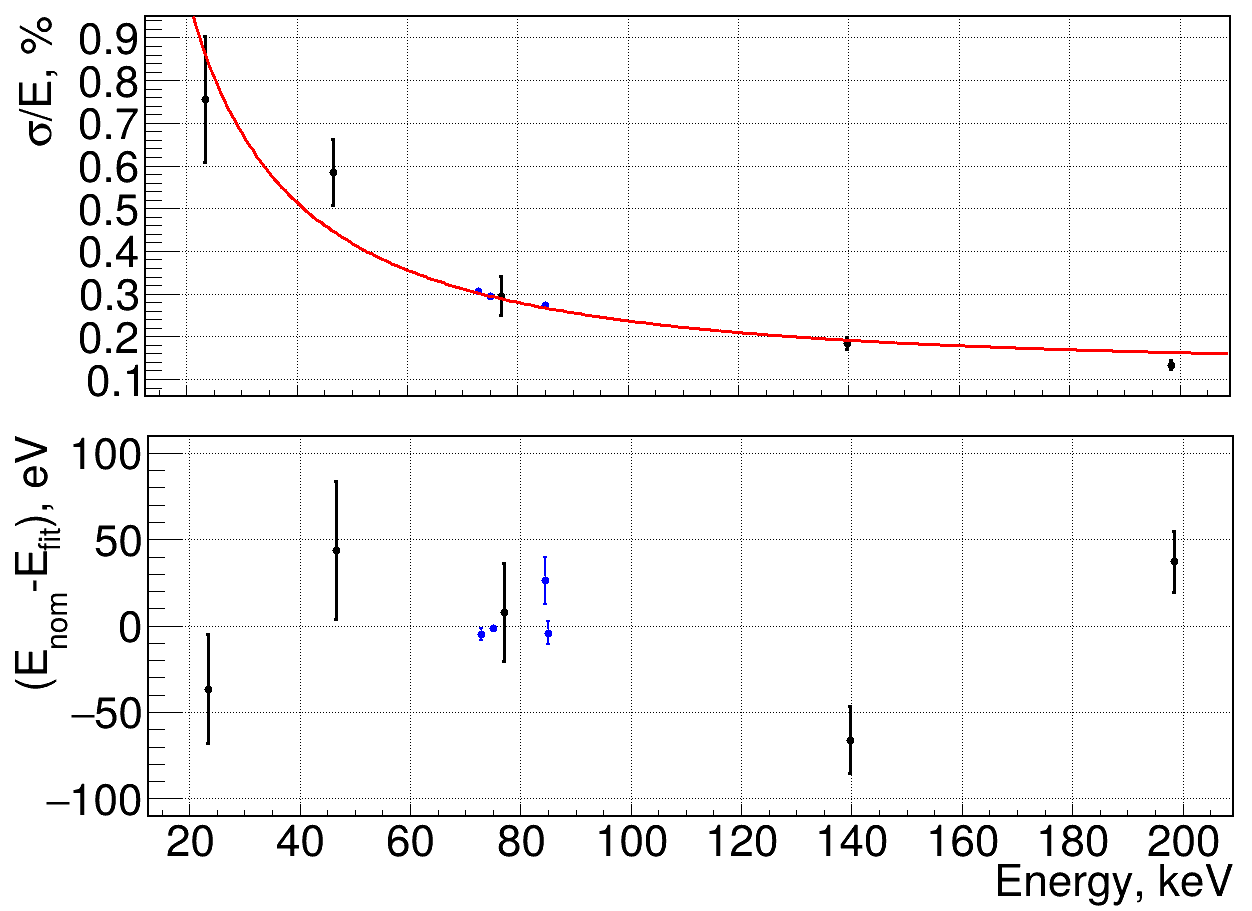}    \caption{\label{fig:calib} Dependence of resolution on energy (top) and energy bias~(bottom) for gamma rays from Table~\ref{tab:ResCalib}. Data points acquired in $\mu$-coincidence are marked with magenta.}
\end{center}
\end{figure}

We proceed with calibration of the resolution dependence on energy utilizing cumulative photo-peaks from gamma rays listed in Table~\ref{tab:ResCalib}. Pb X-ray peaks are evaluated in $\mu$-coincidence. Gamma rays from $^{214}$Pb and $^{214}Bi$ are radon-related, and those from metastable Ge states are induced by thermal neutron capture in the detector material. The dependence of relative resolution on energy is parametrized as
\begin{equation} \label{eq1}
      \frac{\sigma}{E}[\%] = \sqrt{\frac{a^2}{E}+b^2+\frac{c^2}{E^2}},
\end{equation} 
where $\sigma$ is RMS of a photo-peak and $E$ is its nominal energy. The plots illustrating results of the fit can be found in Fig.~\ref{fig:calib}. The best fit parameters are ${a=0.0\pm0.5}$~\%$\cdot$~keV$^{1/2}$, ${b=0.129\pm0.003}$~\% and ${c=19.9\pm0.2}$~\%$\cdot$keV. This calibration allows to evaluate the expected $\sigma_0$(119.7~keV)$=0.252$~keV for the photo-peak of interest.

The nominal gamma-ray energies are consistent with the fit results within $\sim$70~eV for the energy range of 20-200~keV (Fig.~\ref{fig:calib}, bottom). This value can be treated as an uncertainty of the observable mean of the 119.7~keV line. We note that this conservative estimate of uncertainty is smaller than the expected RMS of the peak.

Knowledge of the position and the width of the photo-peak indicating presence of the $^{72m}$Ga state is used to obtain a probability density function (PDF) for the signal from antineutrino capture.

\subsection{\label{sec:SignalPDF} Signal PDF}

\begin{figure}[hbt]
  \begin{center}
    \includegraphics[width=1\linewidth]{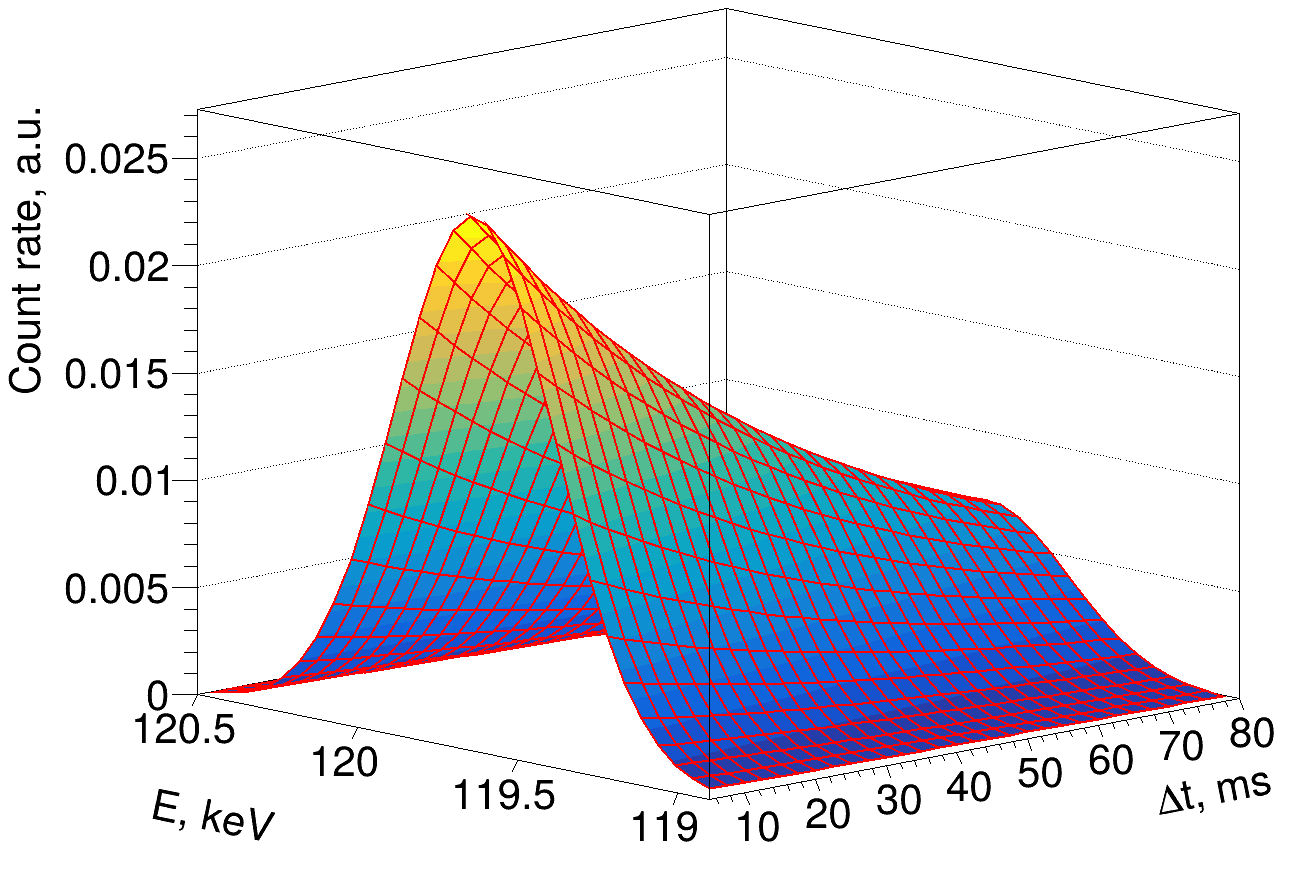} \caption{\label{fig:SigPDF} Visual representation of the 2D signal PDF.}
\end{center}
\end{figure}

We intend to use both spectral and timing information for the antineutrino capture search. Visible energy $E$ corresponding to 119.7 keV from $^{72m}$Ga and de-excitation delay $\Delta t$ relative to the Inhibit signal, induced by a prompt energy deposition, are independent. Thus, the capture signal PDF $S(E,\Delta t)$ can be factorized as
\begin{equation} \label{eq1}
      S(E,\Delta t) = \frac{N_0}{\sqrt{2\pi}\sigma_0}e^{-\frac{1}{2}\cdot\big(\frac{E-E_0}{\sigma_0}\big)^2} \times \frac{1}{\tau}e^{-\Delta t/\tau},
\end{equation}
where $E_0=119.66$~keV, $\sigma_0$=0.252~keV, $\tau=57.3$~ms is a decay time of $^{72m}Ga$ and $N_0$ is the event number of interest. The visual representation of this two-dimensional~(2D) PDF can be found in Fig.~\ref{fig:SigPDF}.

\subsection{\label{sec:SignalPDF} Background PDF}

The 2D background model $B(E,\Delta t)$ can be obtained based on the data from energy sidebands of the expected antineutrino capture peak. In its vicinity $\Delta t$ and $E$ can be treated as independent for accidental background: $B(E,\Delta t)=B(E)\times B(\Delta t)$. We define the sidebands (SB) energy range as 113.4--126.0~keV with exclusion of the 118.4--121.0~keV region of interest (ROI). The former is obtained as $E_0\pm25\sigma_0$ and the latter as $E_0\pm5\sigma_0$. We consider $\Delta t$ in the range from 0.1 to 70.1~ms in this study. The first $\sim$100~$\mu$s after the reset are affected by the baseline recovery. At the $\Delta t$ scale larger than $\sim75$~ms, accumulation of charge from the leakage current makes it possible for a $\sim120$~keV energy deposition to trigger the reset. Thus, these time periods are a subject of inefficiency and are excluded from the analysis.

\begin{figure}[hbt]
  \begin{center}
    \includegraphics[width=0.95\linewidth]{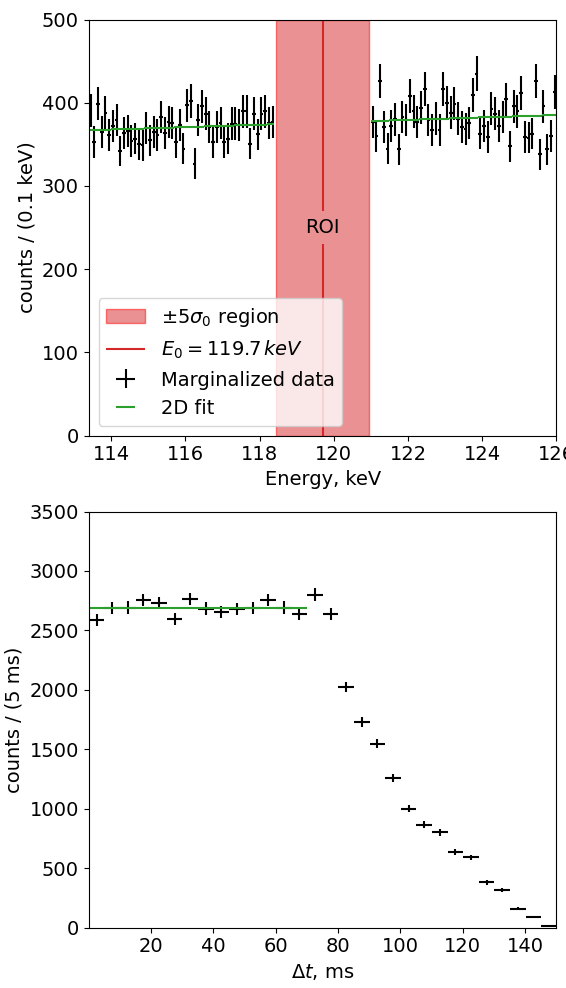} \caption{\label{fig:BgPDF} Projections of the 2D distribution of the SB background events and the background model $B(E,\Delta t)$ onto $E$~(top) and $\Delta t$~(bottom).}
\end{center}
\end{figure}

The function $B(E,\Delta t)=c_0+c_E\cdot E$ provides a reasonable description of the 2D distribution from SB with the $p$-value of 20\%. Adding a term like $c_t\cdot \Delta t$ or a cross-term $c_{t,E}\cdot\Delta t\cdot E$ does not improve the $p$-value significantly and both $c_t$ and $c_{t,E}$ turn out to be consistent with zero within statistical uncertainties. This result confirms factorization of $B(E,\Delta t)$ in the vicinity of ROI. The higher-power terms proportional to $E^2$ or $\Delta t^2$ also do not improve the fit. We conclude that a simple plane is enough for the background description in $(E,\Delta t)$-space. Projections of such a 2D fit are shown in Fig.\ref{fig:BgPDF}.

\section{\label{sec:Results} Sensitivity and Results}

\begin{figure}[hbt]
  \begin{center}
    \includegraphics[width=0.97\linewidth]{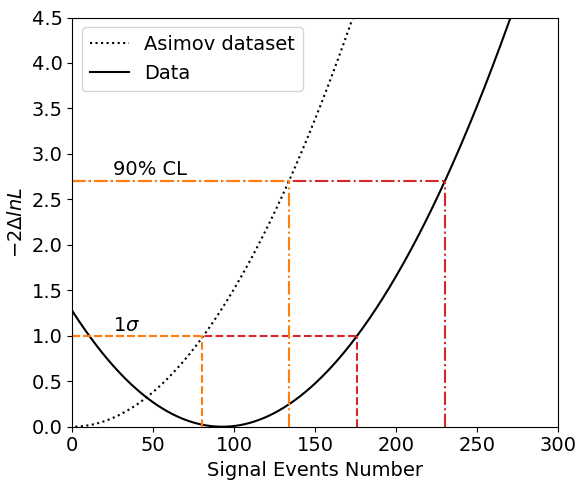} \caption{\label{fig:chi2} Profile of the $-2\Delta \ln L$ for the sensitivity (dotted line) and limit (solid line) evaluation.}
\end{center}
\end{figure}

The sensitivity study for the analysis is performed based on the background model $B(E,\Delta t)$. This model is used to evaluate the expected counts rates and respective uncertainties both for SB and ROI in 2D $(E,\Delta t)$-space under the null-hypothesis. Such combination of SB and ROI acts as an Asimov dataset~\cite{Cowan:2010js}. The two-dimensional histogram containing the Asimov data is fitted with the sum of the background and signal $B(E,\Delta t)$+$S(E,\Delta t)$ by optimizing the Poissonian likelihood. Two parameters of the background model ($c_0$,$c_E$) and the only parameter of the signal ($N_0$) are varied in the fit. A respective profile marginalized over the background parameters can be found in Fig.~\ref{fig:chi2}. The antineutrino capture signal is expressed as the number of capture events $N_0$. The 90\% confidence level (CL) sensitivity (median expected limit) is evaluated using Wilks' theorem. The applicability of this theorem was verified in advance using synthetic data. It can be seen that the limit of 134 antineutrino capture events is expected.

\begin{figure}[h!]
  \begin{center}
    \includegraphics[width=1.0\linewidth]{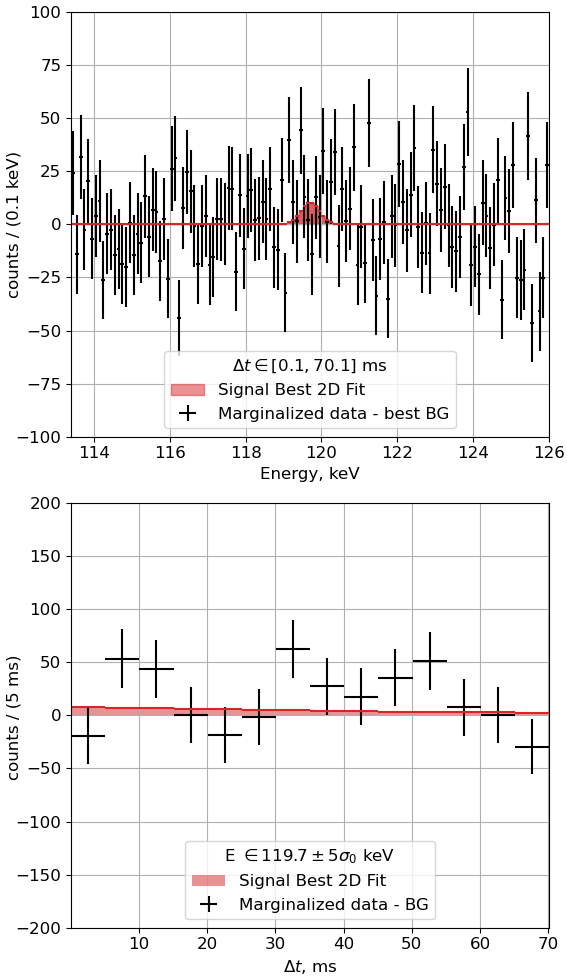} \caption{\label{fig:RES} Projections of the background-subtracted distribution of events onto the $E$ (top) and $\Delta t$ (for ROI in $E$) axes with the best fit signal overlaid (red).}
\end{center}
\end{figure}

The actual limits are evaluated by repeating the procedure described above, but for ROI with true events instead of the Asimov interpolation. Background-subtracted projections are shown along the best fit in Fig.~\ref{fig:RES}, while the $-2\Delta \ln L$ profile is presented in Fig.~\ref{fig:chi2} as a solid black line. It can be seen, that the best fit is consistent with the null-hypothesis within 1.1$\sigma$ and the upper limit is $N_0=230$ events. We convert the obtained $N_0$ limit to the limit on the antineutrino capture cross-section $\sigma_f$ in units of cm$^2/$fission using the equation
\begin{equation} \label{eq6}      N_0=\varepsilon_\mu\varepsilon_\gamma\varepsilon_I\frac{\sigma_f}{4\pi}\frac{P_{th}}{E_f}\big[\frac{T_1}{R_1^2}+\frac{T_2}{R_2^2}\big] n_t,
\end{equation}
where $T_{1,2}$ are in seconds, $P_{th}$ in MeV/s and $R_{1,2}$ in cm for simplicity. The cross-section limits of 5.1 and ${8.0\times10^{-43}}$~cm${^2}$/fission are evaluated for $\varepsilon_I=55\%$ and $\varepsilon_I=35\%$ respectively. These limits can be compared to the only antineutrino capture processes measured at reactors: on a proton~(IBD) and on a deuteron. Respective cross-sections are $(5.94\pm0.09)\times10^{-43}$~\cite{DayaBay:2019yxq} and $(1.17\pm0.16)\times10^{-44}$~cm$^2$/fission~\cite{Vershinsky:1991fv} at power reactors.

The limits obtained in this work do not include the systematic uncertainties of the reactor thermal power, the detector-core distance, the fission fractions and $\varepsilon_\gamma$, which amount to about 2\% in total and are small compared with the $\varepsilon_I$ range.

\section{\label{sec:Discussion} Discussion}

Theoretical estimates for the cross-section of the antineutrino capture on $^{72}$Ge, both inclusive and to $^{72m}$Ga, are absent in literature. Related materials include calculations of the Gamow-Teller strengths for $^{72}Ge$~\cite{Sarriguren:1999vj,Cakmak:2020tot} and the $^{72}Ge(n,p)^{72}Ga$ reaction measurements~\cite{Vetterli:1992zz}. A~dedicated calculation of the cross-section is highly desirable to estimate feasibility of  $^{72}Ge(\bar{\nu},e^+)^{72m}Ga$ observation either with the current generation of HPGe experiments at reactors or with the proposed O(100~kg) setups~\cite{CONUS100}.

A background for $^{72}Ge(\bar{\nu},e^+)^{72m}Ga$ may arise from a $^{72}Ge(n,p)^{72}Ga$ reaction induced by fast neutrons, from the $^{73}Ge$ proton loss in a muon-induced spallation, and from the muon capture $^{72}Ge(\mu^-,\nu_\mu)^{72m}Ga$. Characterization of these backgrounds will be important if a statistically significant signal from $^{72m}Ga$ is observed.

The analysis presented in this work relies on the case of preamplifier resets induced by the prompt energy depositions from antineutrino capture events. Respective probability is estimated as 35-55\%. Significant number of capture events do not trigger the reset and can be searched for as pairs of triggers with the first one of arbitrary energy and the second (delayed) of $~119.7$~keV. The count rate of events in the 20-1700~keV energy range of \nuGeN is about 30~mHz (Spring-Summer 2024). This is much lower than the $\sim10$~Hz rate of resets, induced generally by the leakage current rather than by ionizing radiation. The event-pair search suggests a significantly lower background rate in $\Delta t$-space, but is complicated by the dynamic range of DAQ (only up to 700~keV in the data used in this work). It is also more complicated for the interpretation in terms of the capture cross-section. Nevertheless, we intend to perform such a search for a part of the \nuGeN statistics with extended dynamic range.

The pair-search approach also allows looking for correlations on the scale of up to tens of seconds. Those may include $^{74}Ge(\bar{\nu},e^+)^{74m}Ga$ with the final state de-excitation energy of 59.6~keV and $T_{1/2}=9.5$~s. The excited states of $^{73}Ge$~(66.7~keV with $T_{1/2}\approx0.5$~s and 13.3~keV with $T_{1/2}\approx3.0$~$\mu$s) may be populated by the $^{73}Ga$ decays and hint at $^{73}Ge(\bar{\nu},e^+)^{73}Ga$. The first upper limits on the latter reaction as well as on the neutral current interaction of $^{73}Ge(\bar{\nu},\bar{\nu}')^{73}Ge^*$ were evaluated in ref.~\cite{TEXONO:2008zmq}. We intend to consider these antineutrino interaction channels in future work.

\section{Conclusion}

We proposed to search for the $^{72}Ge(\bar{\nu},e^+)^{72m}Ga$ antineutrino capture tagged by a delayed 119.7~keV energy deposition and performed the first analysis of this kind using 844~kg$\cdot$days of data from the \nuGeN experiment. The analysis utilizing both energy and timing information allows to evaluate a 90\%~CL upper limit of $(5.1$\nobreakdash-$8.0)\times10^{-43}$~cm${^2}$/fission on the capture cross-section. A theoretical calculation of this exclusive cross-section is highly desirable to estimate feasibility of antineutrino capture detection on $^{72}Ge$ in current and proposed germanium detectors at reactors.

\section{Acknowledgments}

The authors are grateful to the KNPP directorate and staff for extensive support and practical help in performing measurements at the reactor site.

\bibliographystyle{ieeetr}
\bibliography{CCGe}
\end{document}